\documentclass[namedreferences,hyperref,optionalrh]{spr-sola}
\usepackage{graphicx}        
\usepackage{color}           
\usepackage{amsmath}         

\usepackage{lmodern}

\chardef\us=`\_

\begin{document}
\begin{frontmatter}

\title{Complex Group Speed of Alfv\'en Waves in Partially Ionised Solar Plasmas with Steady Flows}

\author[addressref={aff1,aff2},corref,email={nfalshehri1@sheffield.ac.uk}]{\inits{N.F.}\fnm{Nada F.}~\snm{Alshehri}\orcid{0009-0008-1922-9581}}
\author[addressref={aff1},email={i.ballai@sheffield.ac.uk}]{\inits{I.}\fnm{Istvan}~\snm{Ballai}\orcid{0000-0002-3066-7653}}
\author[addressref={aff3},email=
{suzana.silva@sheffield.ac.uk}]{\inits{S.}\fnm{Suzana}~\snm{S. A. Silva}\orcid{0000-0001-5414-0197}}
\author[addressref={aff1},email=
{g.verth@sheffield.ac.uk}]{\inits{G.}\fnm{Gary}~\snm{Verth}\orcid{0000-0002-9546-2368}}
\author[addressref=aff3,email={v.fedun@sheffield.ac.uk}]{\inits{V.}\fnm{Viktor}~\snm{Fedun}\orcid{0000-0002-0893-7346}}

\address[id=aff1]{Plasma Dynamics Group, School of Mathematical and Physical Sciences, The University of Sheffield, Hicks Building, Hounsfield Road, Sheffield, S3 7RH, United Kingdom}

\address[id=aff2]{Department of Mathematics, College of Sciences, King Khalid University, Abha 61413, Saudi Arabia}

\address[id=aff3]{Plasma Dynamics Group, School of Electrical and Electronic Engineering, The University of Sheffield, Mappin Street, Sheffield, S1 3JD, United Kingdom}

\runningauthor{Alshehri et al.}
\runningtitle{Complex Group Speed of Alfv\'en Waves in Partially Ionised Plasmas with Steady Flows}

\begin{abstract}
Alfv\'en waves are widely regarded as important carriers of energy through the partially ionised layers of the solar atmosphere. In these plasmas, ion-neutral collisions introduce dissipation and make the wave frequency complex, so that the associated group speed also becomes complex. In this paper, we investigate the complex group speed of Alfv\'en waves in a partially ionised plasma with steady, field-aligned background flow. We aim to determine how collisional coupling, ionisation degree, and background flow modify the transport of wave energy in the lower solar atmosphere. We adopt a two-fluid model for ions and neutrals and consider transverse Alfv\'en perturbations propagating along a uniform magnetic field. Using the linearised governing equations, we derive the dispersion relation and obtain the corresponding complex group speed from its kinematic definition. We then complement this description with an energetic interpretation based on the wave energy balance of the system. We show that the real and imaginary parts of the group speed have distinct physical meanings. The real part governs the propagation of the wave packet, while the imaginary part measures how the damping rate varies with wavenumber. In weakly ionised plasmas, the flow mode displays a much stronger sensitivity to neutral drift than the forward and backward Alfv\'en branches, and may develop a positive imaginary part of the group speed. In strongly ionised plasmas, the overall behaviour is simpler, but the flow mode still retains a distinct transport signature. In the mode-conversion regime, the flow and backward Alfv\'en branches exchange not only their phase speed properties, but also their transport and dissipative characteristics. Our results show that ion-neutral collisions and steady flows modify not only the damping of Alfv\'en waves, but also the way their energy is transported. The complex group speed therefore provides a useful diagnostic of wave propagation and energy transport in partially ionised regions of the solar atmosphere.
\end{abstract}


\keywords{Alfv\'en waves- Magnetohydrodynamics (MHD)-Plasma flows- Ion-Neutral Collisions- Wave damping - Solar: atmosphere}

\end{frontmatter}


\section{Introduction}
\label{S-Introduction}

Magnetohydrodynamic (MHD) waves are widely recognised as having a key role in the transport and dissipation of energy in the solar atmosphere. In particular, Alfv\'en waves have attracted sustained attention because of their ability to propagate along magnetic field lines and carry energy from the photosphere into the chromosphere and corona \citep[e.g.][]{Soler2017,Ballester2018,McMurdo2023}. In partially ionised regions of the solar atmosphere, such as the photosphere and chromosphere, the presence of neutrals introduces physical mechanisms that fundamentally modify wave propagation, including ion-neutral collisions, and ambipolar diffusion \citep{zaqarashvili2011magnetohydrodynamic,Khomenko2012,soler2013alfven}. These effects make partially ionised plasmas intrinsically dissipative and strongly dispersive media, in which the behaviour of Alfv\'en waves differs substantially from that predicted by the fully ionised MHD.

Theoretical descriptions of waves in partially ionised plasmas often require a multi-fluid framework, where charged particles and neutrals are treated as separate but interacting fluids \citep{Khomenko2014,Hunana2022}. Within this approach, ion-neutral collisions act as an efficient mechanism for momentum and energy exchange, leading to wave damping and, potentially, to plasma heating \citep{Leake2014,Soler2016,Kuzma2020,McMurdo2023,McMurdo2025}. In contrast to fully ionised plasmas, where ideal Alfv\'en waves are essentially non-dissipative, partially ionised plasmas naturally support damped modes whose properties depend on the collisional coupling and on the ionisation degree of the medium.

In addition to partial ionisation effects, plasma flows also play an important role in shaping wave dynamics in the solar atmosphere. Observations suggest that ions and neutrals may exhibit different flow velocities, which results in relative drifts between the two species \citep{Khomenko2016,Anan2017,Zapior2022}. Such differential flows introduce Doppler shifts, directional asymmetries in propagation and damping, and may also trigger instabilities or mode coupling \citep{Soler2012,Ballai2015,Martinez2015}. The combined action of ion-neutral collisions and background flows is therefore expected to be a key ingredient in determining the propagation and energetics of waves in partially ionised solar plasmas.

In a recent study \citep[hereafter Paper~I,][]{alshehri2025alfven}, we investigated the properties of Alfv\'en waves in a two-fluid partially ionised plasma in the presence of steady, field-aligned flows. By analysing the dispersion relation, we showed that collisional coupling and differential flows lead to substantial modifications of the \textit{phase speed} and damping rates of Alfv\'en waves. In particular, we identified the appearance of a flow-driven mode associated with the advection of perturbations by neutral motion, as well as flow-induced asymmetries in propagation and damping. Under certain conditions, the interaction between the flow mode and the Alfv\'en branches was shown to produce hybridisation and mode conversion.

While the phase speed provides important information about the propagation of individual oscillations, it does not fully describe the transport of wave energy or information. For this purpose, one must consider the \textit{group velocity}, defined as the derivative of the wave frequency with respect to the wavenumber. In conservative dispersive systems, the group velocity is closely connected to the velocity of energy transport \citep{biot1957general,lighthill1965group,whitham2011linear,brillouin2013wave}. In dissipative media, however, the frequency becomes complex, and the group velocity is, in general, also complex. Its real part is associated with the propagation of the wave packet, while its imaginary part reflects amplitude evolution due to dissipation and dispersion. Although the concept of complex group velocity has been discussed in other dissipative systems, including viscoelastic and absorbing media \citep{muschietti1993real,gerasik2010complex}, it has received little attention in the context of partially ionised plasmas. 

This problem is particularly relevant in the solar atmosphere, where ion-neutral collisions play a central role in chromospheric heating. In such media, the group speed cannot be expected to remain purely real, and its imaginary part may contain additional information about collisional losses, energy redistribution, and the evolution of wave packets. Earlier studies of Alfv\'en waves in static two-fluid plasmas showed that, in the low-collision limit, the group speed tends to the ion Alfv\'en speed, while in the strongly coupled limit it approaches the effective Alfv\'en speed of the combined ion-neutral mixture \citep{soler2013alfven}. The breakdown of the single-fluid approximation at higher frequencies due to ion-neutral decoupling was demonstrated by \citet{zaqarashvili2011magnetohydrodynamic}, further motivating the need for a two-fluid analysis. More recently, \citet{ballai2019linear} showed that ionisation non-equilibrium can introduce additional dispersive effects that influence wave energy transport in solar plasmas.

The present paper aims to extend the analysis of Paper~I by investigating the complex group speed of Alfv\'en waves in a two-fluid partially ionised plasma with steady, field-aligned background flows. Using the same physical framework, we derive and analyse the group velocity associated with the dispersion relation and examine how its real and imaginary parts depend on the collisional parameter, ionisation degree, and relative flow between ions and neutrals. Particular attention is paid to regimes of strong collisional coupling and mode interaction, where significant departures from ideal MHD behaviour are expected. In addition, we discuss the energetic interpretation of the complex group velocity and its connection to energy transport and collisional dissipation in the partially ionised solar atmosphere.

The paper is organised as follows. Section~\ref{S-Formulation} presents the physical model and governing two-fluid equations and derives the dispersion relation for the complex group speed. Section~\ref{S-Energy} introduces the corresponding energy equation and discusses the energetic interpretation of the complex group velocity in terms of energy flux, total wave energy, and collisional dissipation. Section~\ref{S-Results} is devoted to the numerical analysis of the dispersion relation and to the influence of equilibrium flows, collisional coupling, and ionisation degree on the real and imaginary parts of the group speed. Finally, Section~\ref{S-Conclusions} summarises the main findings and discusses their implications for Alfv\'en wave propagation and damping in partially ionised solar plasmas.


\section{Formulation and Governing Equations}
\label{S-Formulation}

The present study builds upon the two-fluid framework introduced in Paper~I. In this section, we summarise the two-fluid framework used to describe transverse Alfv\'en disturbances in a partially ionised plasma with steady, field-aligned flows. Since the governing equations and the corresponding dispersion relation were derived in detail in Paper~I, we recall here only the elements required for the present analysis. We introduce the governing equations, write the dispersion relation in dimensionless form, and define the complex group speed from its kinematic expression.

We consider a partially ionised plasma composed of ions and neutrals, coupled through momentum-exchange collisions, and permeated by a uniform magnetic field $\mathbf{B}_0 = B_0 \hat{\mathbf{z}}$. Both species are assumed to have steady equilibrium flows aligned
with the magnetic field.

{ We restrict our analysis to small-amplitude transverse perturbations polarised in the $y$-direction, i.e. the perturbations of velocities of the two species as well as the magnetic field can be written as  $\mathbf{v}_i=(0,v_{iy},0)$, $\mathbf{v}_n=(0,v_{ny},0)$, and $\mathbf{b}=(0,b_y,0)$. The linearised two-fluid equations can be written as
\begin{equation}
\rho_{0i}\left(\frac{\partial}{\partial t}+V_{i0}\frac{\partial}{\partial z}\right)v_{iy}=
\frac{B_0}{\mu_0}\frac{\partial b_y}{\partial z}-\rho_{0i}\nu_{in}(v_{iy}-v_{ny})
\label{eq:ion}
\end{equation}
\begin{equation}
\rho_{0n}\left(\frac{\partial}{\partial t}+V_{n0}\frac{\partial}{\partial z}\right)v_{ny}=-\rho_{0i}\nu_{in}(v_{ny}-v_{iy})
\label{eq:neutral}
\end{equation}
\begin{equation}
\left(\frac{\partial}{\partial t}+V_{i0}\frac{\partial}{\partial z}
\right)b_y=B_0\frac{\partial v_{iy}}{\partial z}
\label{eq:induction}
\end{equation}
where ${V}_{0i}$ and ${V}_{0n}$ are the equilibrium velocities of ions and neutrals, $\rho_{0i}$ and $\rho_{0n}$ are the equilibrium values of ion and neutral mass densities, and $\nu_{in}$ is the ion-neutral collisional frequency.} Assuming perturbations of the form $e^{i(kz-\omega t)}$ (with $k$ being the real wavenumber and $\omega$ the complex frequency), the above equations lead to a cubic dispersion relation, previously derived in Paper~I. With the dimensionless quantities
\begin{equation}
Y=\frac{\omega}{kc_A}, \quad
X=\frac{\nu_{in}}{kc_A}, \quad
M_i=\frac{V_{i0}}{c_A}, \quad
M_n=\frac{V_{n0}}{c_A},
\label{eq:4}
\end{equation}
where $c_A=B_0/\sqrt{\mu_0\rho_{0i}}$ is the Alfv\'en speed. Similar to the approach presented in Paper~I, we will investigate the problem by considering a coordinate system attached to ions. This allows the use of the Galilean transformation of the coordinate system ($Y^\prime=Y-M_i$, $M_i=0$ and $M_n^\prime=M_n-M_i$), which simplifies the equations. In what follows, we will drop the {\it dash}. As a result, the dispersion relation can be written as
\begin{equation}
Y^3 
+ \left[ iX\left(1 + \frac{1}{\chi}\right) - M_n \right] Y^2 
- \left( 1 + iX M_n \right) Y 
+ \left(M_n-\frac{iX}{\chi} \right) = 0,
\label{eq:DR}
\end{equation}
where $\chi=\rho_{0n}/\rho_{0i}$ is the neutral-to-ion density ratio. For convenience, we adopt the ion rest frame, setting $M_i=0$, so that all quantities are expressed in terms of the relative neutral flow.

The group speed is defined kinematically as
\begin{equation}
C_g=\frac{d\omega}{dk}.
\label{eq:6}
\end{equation}
Using the dimensionless parameters introduced in Eq. (\ref{eq:4}), the dimensionless group speed becomes
\begin{equation}
G = \frac{1}{c_A}\frac{d\omega}{dk}= Y + k\frac{dY}{dk}=Y-X\frac{dY}{dX},
\label{eq:7}
\end{equation}
Here we have used the fact that $X=\nu_{in}/(kc_A)$, so that $k\,d/dk=-X\,d/dX$ when the background plasma parameters are held fixed. Differentiating Eq.~\eqref{eq:DR} implicitly with respect to $k$ yields
\begin{equation}
G = Y - k\,\frac{\partial D/\partial k}{\partial D/\partial Y}.
\label{eq:8}
\end{equation}
where $D(Y,k)=0$ denotes the dispersion relation given by Eq.~\eqref{eq:DR}.
 Using the dispersion relation $D=0$ to eliminate the cubic term $Y^3$
that appears at the intermediate stage, the group speed can be written explicitly as
\begin{equation}
G=-\frac{-M_n Y^2+(-2 - iM_n X)Y+ 3M_n - 2iX/\chi}{3Y^2+ 2\!\left[-M_n + iX\!\left(1+\frac{1}{\chi}\right)\right]Y- 1- iM_n X }.
\label{eq:G_final}
\end{equation}
Although Eq.~\eqref{eq:G_final} provides an exact expression for the complex group speed, it does not offer direct physical insight. Separating $G$ into real and imaginary parts leads to lengthy expressions that obscure the physical meaning of this relation, in particular, the role of energy transport and collisional dissipation.

This limitation motivates the need for an alternative formulation. In the following subsection, we develop an energetic approach based on the energy conservation equation, which allows a clearer physical interpretation of both the real and imaginary parts of the group speed.

\subsection{Energy Equation and Energetic Interpretation of the Group Speed}
\label{S-Energy}

To interpret the complex group speed obtained from the dispersion relation, we consider the energy balance of the two-fluid plasma system and identify the terms responsible for energy transport and collisional losses. 




The derivation follows directly from the governing equations introduced in Section~\ref{S-Formulation}. The ion momentum equation (\ref{eq:ion}) is multiplied by $v_{iy}$, the neutral momentum equation (\ref{eq:neutral}) by $v_{ny}$, and the induction equation (\ref{eq:induction}) by $b_y/\mu_0$. Adding the resulting equations gives the energy balance equation

\begin{equation}
\frac{\partial E}{\partial t}+\frac{\partial F}{\partial z}=-\,Q,
\label{eq:plasma_energy1}
\end{equation}
where $E$ is the total perturbation energy density, $F$ is the energy flux, and $Q$ represents collisional energy loss due to ion-neutral friction. In the above equation, the function $E$ is defined as
\begin{equation}
E =\frac{1}{2}\rho_{0i} v_{iy}^2+\frac{1}{2}\rho_{0n} v_{ny}^2+\frac{b_y^2}{2\mu_0},
\label{eq:E_total}
\end{equation}
and it represents the total perturbation energy density. In this expression, the three terms on the right-hand side denote the kinetic energies of ion and neutral species, as well as the magnetic energy. The particular form of the energy flux reads
\begin{equation}
F =-\frac{B_0}{\mu_0}v_{iy}b_y+\frac{1}{2}\rho_{0i} V_{i0}v_{iy}^2+\frac{1}{2}\rho_{0n} V_{n0}v_{ny}^2+\frac{V_{i0}b_y^2}{2\mu_0},
\label{eq:F_total}
\end{equation}
where the first term on the right-hand side represents the standard Poynting flux associated with the coupling between the ion velocity perturbation and the magnetic field perturbation. The second and third terms describe the advection of ion and neutral kinetic energy by their respective background flows, while the fourth term represents the advection of magnetic perturbation energy by the ion background flow. Thus, the total energy flux contains both electromagnetic and flow-driven contributions. The collisional dissipation term can be written as
\begin{equation}
Q = \rho_{0i} \nu_{in}(v_{iy}-v_{ny})^2.
\label{eq:Q_total}
\end{equation}
Equation~\eqref{eq:plasma_energy1} has the form of a conservation law with a source term. If $Q=0$, changes in the local perturbation energy are balanced only by the $z$-derivative of the energy flux of perturbations (more generally, by the divergence of the energy flux). In the present system, however, ion-neutral collisions remove energy from the wave motion, so that the wave energy is not conserved.
 


For monochromatic perturbations, the instantaneous energy density and energy flux oscillate rapidly over a wave cycle. Since the group speed characterises net energy transport, the physically relevant quantities are those averaged over one wave period. This averaging procedure removes purely oscillatory terms that do not contribute to net transfer, leaving only the effective transport scales required to interpret the group speed.

Using the standard complex representation for harmonic perturbations and averaging over one wave period, we obtain
\begin{equation}
\overline{E}=\frac{1}{4}\rho_{0i} |v_{iy}|^2+\frac{1}{4}\rho_{0n} |v_{ny}|^2+\frac{|b_y|^2}{4\mu_0},
\label{eq:Ebar}
\end{equation}
\begin{equation}
\overline{F}=\frac{B_0}{2\mu_0}\mathrm{Re}\!\left(v_{iy} b_y^\ast\right)+\frac{1}{4}\rho_{0i} V_{i0}|v_{iy}|^2+\frac{1}{4}\rho_{0n} V_{n0}|v_{ny}|^2+\frac{V_{i0}|b_y|^2}{4\mu_0},
\label{eq:Fbar}
\end{equation}
and
\begin{equation}
\overline{Q}=\frac{1}{2}\rho_{0i} \nu_{in}|v_{iy}-v_{ny}|^2.
\label{eq:Qbar}
\end{equation}
In these expressions, the overbar denotes averaging over one wave period, the star denotes complex conjugation, and $\mathrm{Re}$ denotes the real part. Having defined the averaged energetic quantities, we now derive the exact modal damping relation for the class of monochromatic perturbations considered here, and then relate it to the imaginary part of the complex group speed. To maintain consistency with the reference frame used in the kinematic approach to the group speed, in the expression of the averaged energy flux (\ref{eq:Fbar}), the second and fourth terms vanish as these are evaluated in a coordinate system where ions are at rest, i.e., $V_{i0}=0$.

The energy balance equation provides an energetic interpretation of the group speed and clarifies its connection with the kinematic definition introduced above. In a conservative system, where $Q=0$, the group speed may be written as the ratio between the averaged energy flux and the averaged energy density, i.e.
\begin{equation}
C_g = \frac{\overline{F}}{\overline{E}}.
\label{eq:Cg_energy}
\end{equation}
 This relation expresses the fact that, in the absence of dissipation, the group speed coincides with the velocity of energy transport \citep{worrall2012effect}.

However, in dissipative systems, the above definition has to be generalised. In the partially ionised plasma considered here, ion-neutral collisions introduce dissipation ($Q \neq 0$), and the wave frequency becomes complex, i.e. $\omega = \omega_r + i\omega_i$. As a result, the wave energy is no longer conserved, and Eq.~\eqref{eq:Cg_energy} cannot be directly applied.

For the harmonic perturbations analysed in this paper, the amplitude of variables varies as $e^{\omega_i t}$; therefore, the wave energy varies as $\overline{E}(t) \propto e^{2\omega_i t}$. Differentiating with respect to time gives
\begin{equation}
\frac{d\overline{E}}{dt} = 2\omega_i \overline{E}.
\end{equation}
Substituting the temporal variation of the averaged energy into the averaged energy balance equation gives
\begin{equation}
2\omega_i \overline{E}+\frac{\partial \overline{F}}{\partial z}=-\overline{Q}.
\label{eq:omegai_balance}
\end{equation}
This relation shows that the imaginary part of the frequency is directly linked to collisional energy loss. Because we consider monochromatic perturbations with a strictly real wavenumber $k$ in a homogeneous equilibrium, the period-averaged wave amplitudes are spatially uniform. Consequently, the spatial divergence of the averaged energy flux vanishes identically, $\partial \overline{F}/\partial z = 0$, for each Fourier mode. Under these conditions, Eq.~\eqref{eq:omegai_balance} reduces to
\begin{equation}
\omega_i = -\frac{\overline{Q}}{2\overline{E}}.
\label{eq:omegai_energy1}
\end{equation}
Thus, the ratio $\overline{Q}/(2\overline{E})$ provides an exact expression for the temporal damping rate of an individual monochromatic mode in terms of the ratio of the averaged collisional loss to the averaged stored energy.

It is important to note, however, that this quantity is not the imaginary part of the group speed. While Eq.~\eqref{eq:omegai_energy1} describes the temporal damping of a single Fourier component, the group speed characterises the propagation of a wave packet composed of a continuous spectrum of such components. Since $\omega_i$ depends on $k$, differentiating Eq.~\eqref{eq:omegai_energy1} with respect to $k$ yields the imaginary part of the group speed in the kinematic sense,
\begin{equation}
\mathrm{Im}(C_g) = \frac{d\omega_i}{dk} = -\frac{d}{dk}\left(\frac{\overline{Q}}{2\overline{E}}\right).
\label{eq:ImCg_general}
\end{equation}
This result shows that the imaginary part of the group speed is determined not by the damping rate itself, but by how this damping rate changes with wavenumber.

To compare the energetic description of the waves with the kinematic group speed derived from the dispersion relation, it is convenient to rewrite the energy equation in the same dimensionless variables. This allows both approaches to be expressed in terms of the same characteristic scales and makes the energetic and kinematic group speeds directly comparable. Accordingly we introduce
\begin{equation}
\tilde{E}=\frac{\overline{E}}{\rho_{0i} c_A^2 },
\quad
\tilde{Q}=\frac{\overline{Q}}{\rho_{0i} k c_A^3}.
\end{equation}
Similarly, the averaged energy flux is naturally scaled by $\rho_{0i}c_A^3$, so that
\begin{equation}
\tilde{F}=\frac{\overline{F}}{\rho_{0i}c_A^3}.
\end{equation}
Substituting these expressions into Eq.~\eqref{eq:omegai_energy1} gives
\begin{equation}
\omega_i= -\frac{\rho_{0i} k c_A^3 \tilde{Q}}{2\rho_{0i} c_A^2 \tilde{E}}=-kc_A\frac{\tilde{Q}}{2\tilde{E}}.
\end{equation}

Results presented in Paper~I revealed that the considered configuration allows the propagation of three waves: the counter-propagating Alfv\'en waves and a flow mode that is connected to the presence of the flowing neutrals. For the $j$-th mode (here the index $j$ denotes one of the Alfv\'en modes or the flow mode), we define
\begin{equation}
\Gamma_j=\frac{\tilde{Q}_j}{2\tilde{E}_j},
\label{eq:Gamma_j}
\end{equation}
so that $\omega_{i,j}\approx -kc_A\Gamma_j$. The dimensionless group speed is, therefore, defined as
\begin{equation}
G_j=\frac{1}{c_A}\frac{d\omega_j}{dk},
\label{eq:26}
\end{equation}
so, its imaginary part can be written as 
\begin{equation}
\mathrm{Im}(G_j) =\frac{1}{c_A}\frac{d\omega_{i,j}}{dk}=-\Gamma_j-k\frac{d\Gamma_j}{dk}.
\end{equation}
Given the particular form of the dimensionless variable $X$ defined by Eq. (\ref{eq:4}), it follows that $k\,d/dk=-X\,d/dX$. Therefore, the imaginary part of the dimensionless group speed can be written as
\begin{equation}
\mathrm{Im}(G_j) = -\Gamma_j + X\frac{d\Gamma_j}{dX}.
\end{equation}
This form is useful because it is expressed in terms of the collisional parameter $X$, which is used throughout the numerical analysis. Using Eq.~\eqref{eq:Gamma_j}, this becomes
\begin{equation}
\mathrm{Im}(G_j) = -\frac{\tilde{Q}_j} {2\tilde{E}_j} + X\frac{d}{dX}\left( \frac{\tilde{Q}_j}{2\tilde{E}_j}\right).
\label{eq:ImG_energy_final}
\end{equation}
The real part of the energetic group speed is given by the usual energy transport velocity, i.e.
\begin{equation}
\mathrm{Re}(G_j) =\frac{\tilde{F}_j}{\tilde{E}_j}.
\end{equation}
Accordingly, the real part of the complex group speed is interpreted through the usual energy-transport velocity, while the imaginary part follows from the wavenumber dependence of the exact monochromatic damping rate. Combining the real and imaginary parts, we finally obtain that the dimensionless group speed based on energetic considerations can be written as
\begin{equation}
G_j=\frac{\tilde{F}_j}{\tilde{E}_j} +i\left[-\frac{\tilde{Q}_j}{2\tilde{E}_j} +X\frac{d}{dX}\left(\frac{\tilde{Q}_j}{2\tilde{E}_j}\right)\right].
\label{eq:G_energy_final}
\end{equation}
Equation~\eqref{eq:G_energy_final} provides an energetic estimate of the complex group speed. It shows that the real part is controlled by the ratio between energy flux and energy density, while the imaginary part is controlled by the collisional energy-loss fraction and its variation with the collision parameter $X$. 

It is worth noting that interpreting the group speed in a highly dissipative medium requires a careful physical approach. Since in a dissipative plasma the group speed given by Eq. (\ref{eq:26}) is complex, there is a certain level of ambiguity regarding packet propagation \citep{muschietti1993real,gerasik2010complex}. In the weakly ($X \ll 1$) or strongly ($X \gg 1$) dissipative limit, the imaginary part $\mathrm{Im}(G)$ is negligible, and $\mathrm{Re}(G)$ aligns with both the physical signal speed and the energy velocity. However, in the intermediate collisional regime where $X \approx 1$, a physical wave packet undergoes severe spatial and temporal distortion due to differential damping across its constituent Fourier components \citep{muschietti1993real}. As a consequence, the peak of a real wave packet shifts, meaning $\mathrm{Re}(G)$ should be interpreted primarily as a localised kinematic measure of the energy transport ratio $\overline{F}/\overline{E}$ rather than the quantity that reflects the velocity of an invariant envelope.

The sign of the imaginary part of the group speed is determined by the relative size of the terms in the square bracket in Eq. (\ref{eq:G_energy_final}). The quantity in the square bracket will be positive as long as
\[
-\Gamma_j+X\frac{d\Gamma_j}{dX}>0.
\]
This equation can be rearranged such that the above condition transforms into 
\begin{equation}
    \frac{d(\ln \Gamma_j)}{d(\ln X)}>1, \quad \mbox{or} \quad \frac{d}{dX}\left(\frac{\Gamma_j}{X}\right)>0. 
\end{equation}
This relation suggests that the imaginary part of the group speed will be positive as long as $\Gamma_j$ grows with $X$ faster than linearly, or equivalently, $\Gamma_j/X$ is increasing. These relations have important consequences for the way the different branches are damped. Since $\Gamma_j={\tilde Q}_j/(2{\tilde E}_j)$, the sign of the imaginary part of the energetic group speed estimate is determined by the variation of the damping-to-energy ratio with the collisional parameter. In particular, $\mathrm{Im}(G_j)<0$ implies that $\Gamma_j/X$ decreases with $X$, meaning that the collisional dissipation does not increase sufficiently rapidly relative to the stored energy of particular modes. The sign of $\mathrm{Im}(G_j)$, therefore, indicates how the modal damping rate varies across the spectrum. If $\mathrm{Im}(G_j)<0$, neighbouring components with larger wavenumber are damped more strongly, whereas if $\mathrm{Im}(G_j)>0$, the damping rate becomes less negative with increasing wavenumber. This means that the sign of $\mathrm{Im}(G_j)$ determines whether collisional damping preferentially suppresses the higher- or lower-wavenumber components of a packet, and hence how the spectral envelope is reshaped.

Before we proceed and analyse the variation of the group speed of waves, let us make one important remark. Traditionally, the appearance of dispersion is connected to physical mechanisms that create some internal scales (e.g. Hall effect, finite Larmor radius, stratification, waveguide geometry) or restoring mechanisms that depend on wavelength or frequency. The result of the above dispersion mechanism is that the frequency of waves remains real, but the waves reshape because different wavelengths travel differently. The collisional effects discussed here introduce a form of dissipative dispersion that differs from dispersion in the traditional conservative sense. Collisions between particles (although this is true for any kind of dissipation) do not introduce an additional restoring force, but rather a frequency-dependent dissipation and coupling between the two fluids. As a result, neighbouring Fourier components not only propagate differently, but also are damped differently. In this sense, the medium acquires a dispersive response through dissipation itself. This interpretation is also consistent with the general causal link between absorption and phase response, i.e. in a linear dissipative medium, the dissipative and dispersive parts of the response are not independent, but are connected through the Kramers-Kronig relations. Thus, ion-neutral collisions modify not only the damping rate, but also the real propagation properties of the waves, leading naturally to a complex group speed whose real and imaginary parts describe transport and wavelength-dependent attenuation, respectively.

\section{Numerical Results and Discussion}
\label{S-Results}

In this section, we analyse the complex group speed of Alfv\'en waves in a partially ionised plasma with background flows. The group speed is evaluated from the kinematic expression given by Eq. (\ref{eq:8}), where $Y=\omega/(kc_A)$ is the complex dimensionless frequency and $D(Y,k)=0$ denotes the dispersion relation.

For each value of the collisional parameter $X$, the dispersion relation has three roots. Following the classification introduced in Paper~I, these roots are identified as the forward and backward Alfv\'en modes, and the flow mode. The corresponding values of $G$ are then evaluated separately for each branch.

The energetic formulation developed in Section~\ref{S-Energy} will be used only for interpretation by taking into account that the real part of the group speed is associated with energy transport, while the imaginary part depends on the collisional energy-loss ratio and its variation with the collision parameter $X$ (see Eq.~\eqref{eq:G_energy_final}).


%

%
%
%



\subsection{Weakly ionised plasma (\texorpdfstring{$\chi=2$}{chi=2})}

\begin{figure}   
\centerline{\hspace*{0.015\textwidth}
         \includegraphics[width=0.515\textwidth,clip=]{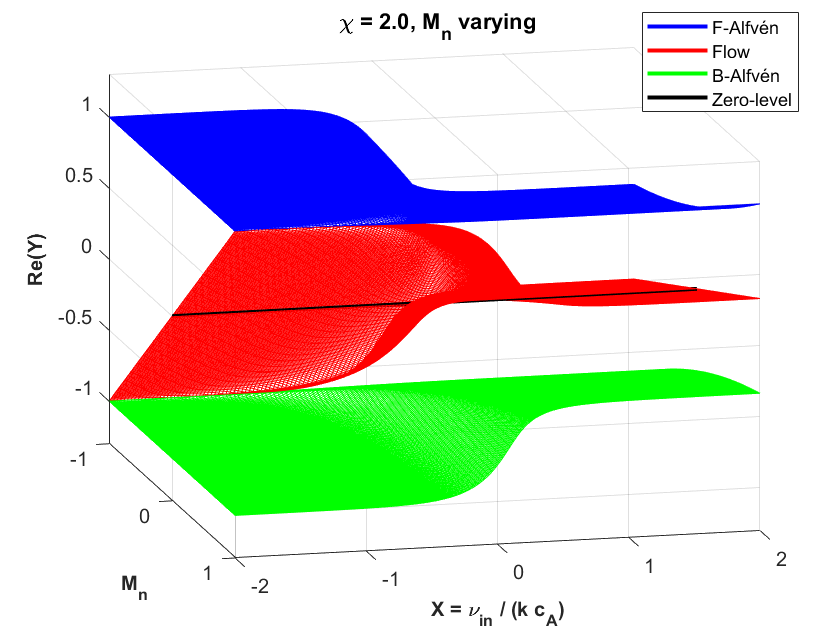}
         \hspace*{-0.03\textwidth}
         \includegraphics[width=0.515\textwidth,clip=]{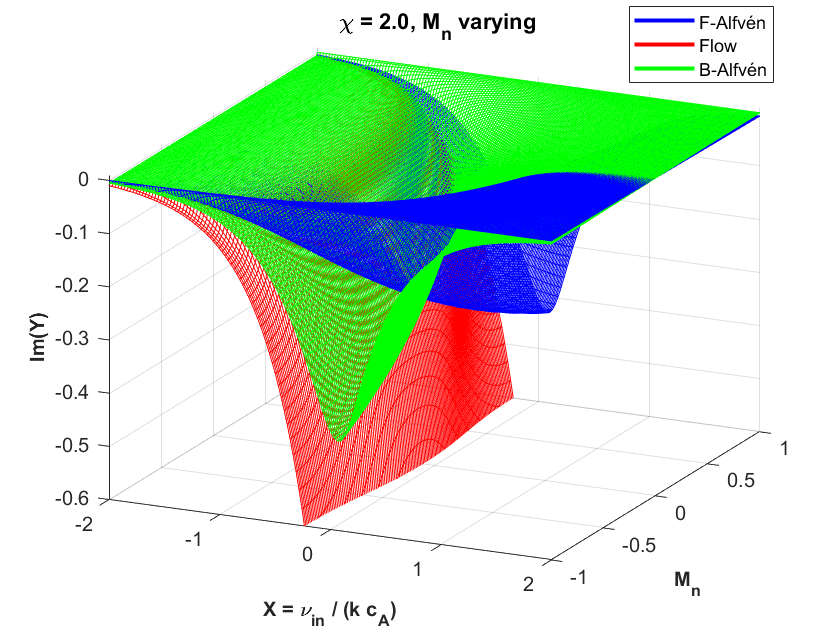}
        }


\centerline{\hspace*{0.015\textwidth}
         \includegraphics[width=0.515\textwidth,clip=]{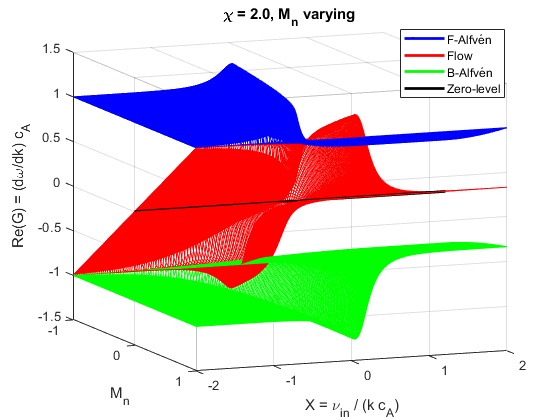}
         \hspace*{-0.03\textwidth}
         \includegraphics[width=0.515\textwidth,clip=]{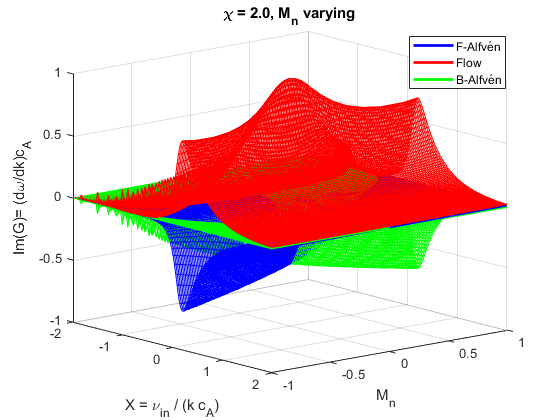}
        }
\caption{The real and imaginary parts of the dimensionless frequency $Y=\omega/(k c_A)$ (top row) and the corresponding real and imaginary parts of the group speed $G = (d\omega/dk)/c_A$ (bottom row), plotted as functions of the collisional parameter, $X$, and varying neutral Mach number $M_n$. The forward and backward Alfv\'en modes and the flow mode are shown using different colours, and the black curve marks the transition between forward and backward propagation of the flow mode. These results were obtained for the weakly ionised case $\chi=2$.}
\label{fig2}
\end{figure}

To interpret the behaviour of the group speed, it is useful to compare it directly with the phase speed solutions obtained in Paper~I. Figure~\ref{fig2} presents a four-panel comparison between the dimensionless phase speed solutions (top row, as obtained in Paper~I) and the corresponding group speeds (bottom row) plotted in terms of the dimensionless collisional parameter, $X$, and the neutral Mach number, $M_n$. The top panels show the real and imaginary parts of the dimensionless frequency $Y=\omega/(k c_A)$, while the bottom panels display the corresponding real and imaginary parts of the dimensionless group speed $G = (d\omega/dk)/c_A$. This combined representation allows a direct comparison between the dispersion properties of the waves and their transport characteristics, and serves as a reference case for the analysis that follows. The surfaces corresponding to forward and backward Alfv\'en modes are shown in blue and green lines, while the results corresponding to the flow mode are shown in red. 

The real part of the phase speed, shown in the $\mathrm{Re}(Y)$ surface, exhibits the expected behaviour of the forward and backward Alfv\'en modes: for weak collisional coupling, the two branches are centred around their usual Doppler-shifted values, whereas with increasing $X$, they gradually flatten and approach the strongly coupled regime. In contrast, the flow mode varies much more strongly with $M_n$, reflecting its direct attachment to the neutral background motion. The transition of this branch from positive to negative phase speed across the zero-level surface highlights the fact that the propagation direction of the flow mode is controlled primarily by the neutral flow, while collisions progressively modify its character.

The imaginary part of the phase speed, $\mathrm{Im}(Y)$, confirms that all three modes are damped, with the strongest attenuation occurring in the intermediate collisional regime. This is the range in which ion-neutral momentum exchange is most effective. The damping of the two Alfv\'en modes remains comparatively smooth across the parameter space, whereas the flow mode develops a much larger damping. This indicates that the flow mode is far more sensitive to collisional dissipation than the two Alfv\'en modes.

The group speed surfaces (bottom row) show a similar overall organisation, but they make the regions of strongest modal restructuring more visible. The real part of the group speed (bottom left panel) broadly follows the behaviour of $\mathrm{Re}(Y)$, yet its extrema are more pronounced. The forward and backward Alfv\'en branches retain positive and negative energy-transport speeds, respectively, while the flow mode shows a much stronger dependence on both $X$ and $M_n$. In particular, the flow branch bends sharply in the region where the phase speed surface changes curvature most rapidly, indicating that the energy transport properties of this mode are especially sensitive to collisional coupling. The imaginary part of the group speed (bottom right panel) displays the most interesting difference between the Alfv\'en and flow modes. The two Alfv\'en waves are characterised mainly by negative values of $\mathrm{Im}(G)$, consistent with the usual picture of damped wave-packet propagation. The flow mode, however, develops an extended region of positive $\mathrm{Im}(G)$, particularly around intermediate collisional frequencies. This does not imply temporal growth of the mode; rather, it shows that the damping rate varies with wavenumber in a qualitatively different way from the Alfv\'en modes. In other words, the flow mode undergoes a much stronger reorganisation of its packet properties as collisions increase, which is consistent with its drift-dominated nature and its stronger dependence on the neutral background flow.

To better understand the meaning of the obtained variation for $G$, as well as the connection between the observed variation of the phase and group speeds, we plot a cross-cut through the surfaces in Fig 1 at $M_n=0.5$, and these are shown in the four panels of Fig 2. The curves corresponding to forward and backward Alfv\'en modes are shown by blue and green lines, while the results corresponding to the flow mode are shown in red. The results obtained for phase speed are shown by solid lines, and the results for the group speed are displayed by dashed lines.
\begin{figure} [!ht]   
\centering
\includegraphics[width=120mm]{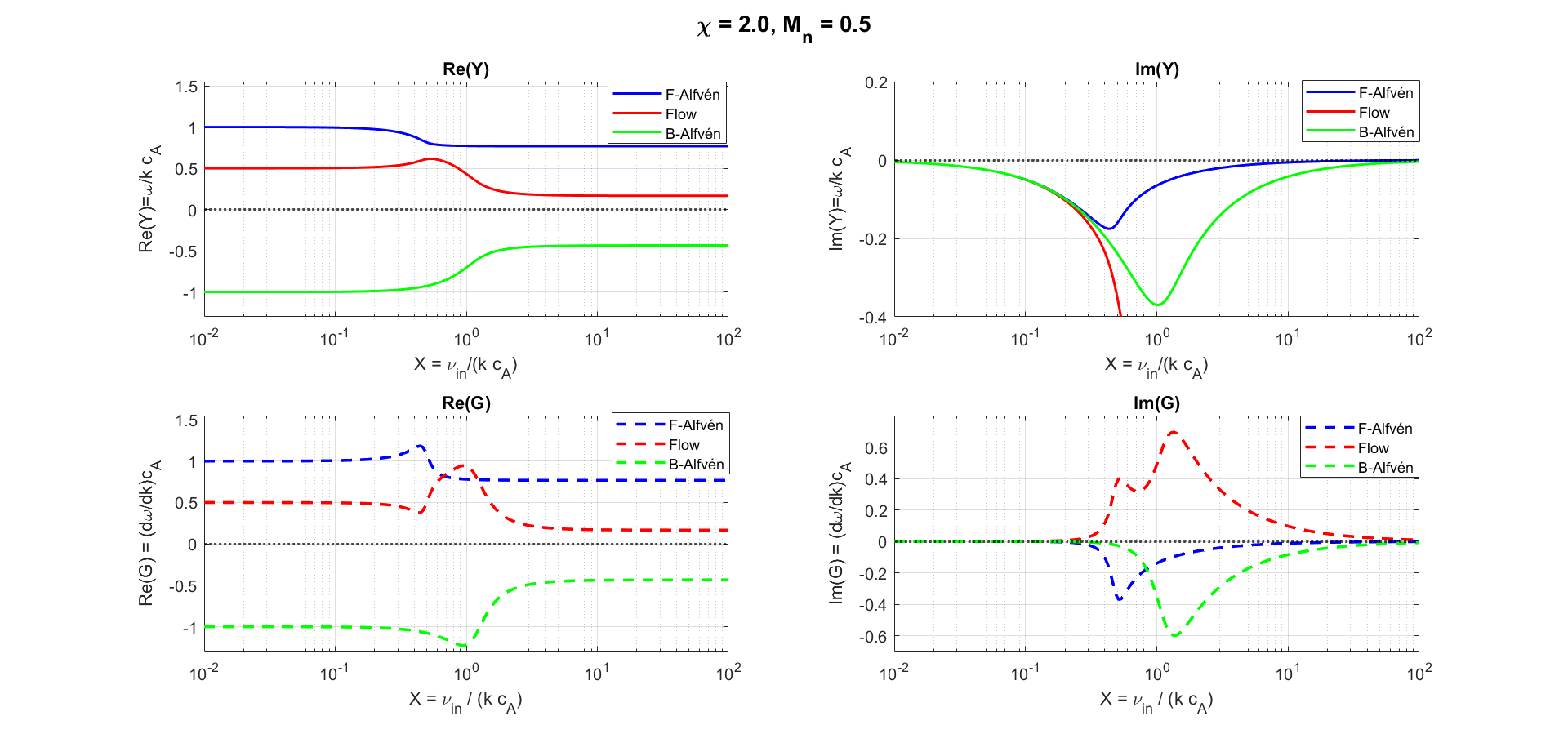}\small
\caption{Real and imaginary parts of the dimensionless frequency $Y=\omega/(k c_A)$ and the corresponding real and imaginary parts of the dimensionless group speed $G=(\mathrm{d}\omega/\mathrm{d}k)/c_A$ as functions of the collisional parameter $X=\nu_{in}/(k c_A)$ for $\chi = 2.0$ and $M_n = 0.5$. The top row shows the phase speeds branches $\mathrm{Re}(Y)$ and their collisional damping rates $\mathrm{Im}(Y)$, while the bottom row displays the associated energy–transport speeds $\mathrm{Re}(G)$ and their imaginary components $\mathrm{Im}(G)$, which quantify the wavenumber dependence of the damping rate and hence the spectral reshaping of the packet envelope. The forward (F) and backward (B) Alfv\'en modes and the flow mode are distinguished by different colours defined in the legend. A logarithmic scale is used for $X$ to capture the transition between weakly and strongly collisional regimes.}
\label{fig3}
\end{figure}

Comparing the real and imaginary parts of the phase and group speeds, several conclusions can be drawn that help better understand the variation of these quantities. First, the extreme points (maxima/minima) of the group speeds coincide with the inflexion points of the real and imaginary parts of the phase speed. This result is very easy to understand, taking into account Eq. (\ref{eq:7}). Splitting the dimensionless group speed into its real and imaginary parts yields
\[
\mathrm{Re}(G)=\mathrm{Re}(Y)-X\frac{d\mathrm{Re}(Y)}{dX}, \quad \mathrm{Im}(G)=\mathrm{Im}(Y)-X\frac{d\mathrm{Im}(Y)}{dX}.
\]
The extreme points of the real and imaginary parts of the group speed correspond to the values of $X$ where the first-order derivative of $\mathrm{Re}(G)$ and $\mathrm{Im}(G)$ vanish, i.e.
\[
\frac{d\mathrm{Re}(G)}{dX}=-X\frac{d^2\mathrm{Re}(Y)}{dX^2}=0, \quad \frac{d\mathrm{Im}(G)}{dX}=-X\frac{d^2\mathrm{Im}(Y)}{dX^2}=0,
\]
so, indeed, the locations of the extreme points of parts of the group speed correspond to the points where the second-order derivatives of the real and imaginary parts of the phase speed vanish, i.e. their inflexion points. Here, the curvature of the functions is changing.

Physically, the inflexion points identify the collisionality range in which the propagation or damping properties of modes are modified most rapidly, and therefore where the wave response is most sensitive to ion-neutral coupling. Since the group speed measures how a wave packet responds to changes in wavelength, it becomes most extreme at the values where the phase speed curve bends most strongly. That is why the extreme values of $\mathrm{Re}(G)$ correspond to the collisionality range where the packet transport properties are being reorganised most efficiently. The inflexion points in the imaginary part of $Y$ mean the damping is not just large or small, but changing curvature, i.e. the way dissipation responds to collisions is itself being restructured. Therefore, an extreme value in $\mathrm{Im}(G)$ denotes the parameter range where the wavenumber dependence of damping is changing most strongly.

Another interesting characteristic visible in Figure (\ref{fig3}) is that the imaginary part of the group speed is practically zero for a large part of the domain $X<1$, and the variation of this quantity for $X\gg1$ also points towards the situation when $\mathrm{Im}(G)\to 0$. In those limits, the damping rate $\mathrm{Im}(Y)$ changes only slowly with $X$, so the derivative term is small. At low collisionality, the fluids are nearly decoupled, and damping is weak. At high collisionality, the two fluids move almost together, and the system approaches a single-fluid limit, so the damping again becomes weak and slowly varying. In both limits, $\mathrm{Im}(G)$ remains small because both terms in its expression are small or nearly cancel. When $X\sim 1$, the collisional timescale is comparable to the wave timescale, so momentum exchange between ions and neutrals is most effective. This is also the region where the phase speed branches bend the most strongly (see top left panel) and where the damping curves develop their largest curvature (top right panel). Because the group speed depends on the derivative of $Y$, this is exactly where $\mathrm{Re}(G)$ and $\mathrm{Im}(G)$ show their strongest variations with $X$. 

Probably the most interesting result shown in Figure (\ref{fig3}) is that while the imaginary part of the group speed corresponding to the two Alfv\'en modes is negative, $\mathrm{Im}(G)$ for the flow modes stays positive. In the case of the two Alfv\'en modes, $\mathrm{Im}(G)<0$ because the derivative term in its expression is not large enough to overcome the negative value of $\mathrm{Im}(Y)$. Alfv\'en waves are proper waves (in the sense that they appear due to a restoring force) and display ordinary damping. Collisions remove energy, and the wavenumber dependence of that damping does not become extreme enough to reverse the sign of $\mathrm{Im}(G)$. 

In contrast, the flow mode cannot be classified as a wave in the traditional sense, as it is not a response to any restoring force. At low values of $X$, the flow mode is an advected disturbance of the neutral species, so that $\mathrm{Re}(Y)\approx M_n$. As $X$ increases, collisions couple the neutrals more strongly to the charged component, and the branch is restructured quite rapidly. That strong restructuring produces large slopes and curvature in both $\mathrm{Re}(Y)$ and $\mathrm{Im}(Y)$. As a result, the derivative term $-Xd\mathrm{Im}(Y)/dX$ can become larger than $|\mathrm{Im}(Y)|$ making $\mathrm{Im}(G)>0$ even though $\mathrm{Im}(Y)$ remains negative. That is why a positive $\mathrm{Im}(G)$ for the flow mode means that the damping rate changes with wavenumber in an anomalously strong way. In the case of the flow mode, collisions do not just damp the wave; collisions also repartition its energy between neutral motion, ion motion, and magnetic response. Considering the energetic aspect, the flow modes will have a positive imaginary part of the group speed when their effective damping-to-energy ratio increases with $X$ faster than linearly.

Finally, let us discuss the peculiar variation of the imaginary part of $G$ in the case of flow modes, in particular, the fact that the variation of this quantity has two maxima. These extreme points coincide approximately with the locations of the imaginary part of the group speed of the two Alfv\'en modes. This behaviour suggests that all three modes are being modified most strongly within the same collisional window, namely the regime in which ion-neutral momentum exchange is most effective, i.e. when the collisional dissipation energy ${\tilde Q}_j$ varies the most with $X$. The common location of these extrema reflects the fact that the same collisional mechanism controls the damping of all branches. Their opposite signs, however, reveal a fundamental difference in modal response. For the Alfv\'en modes, the collisional interaction enhances the effective attenuation of waves, leading to negative minima of $\mathrm{Im}(G)$. For the flow mode, the same coupling drives a rapid restructuring of the mode and of its damping-to-energy ratio, so that the derivative contribution to $\mathrm{Im}(G)$ dominates and produces a positive maximum. Thus, the coincidence in $X$ means a common physical origin, while the sign difference reflects the different energetic character of the Alfv\'enic and flow branches. Ultimately, this ion–neutral collisional coupling range is simultaneously maximising the dissipative effect on the Alfv\'en waves and maximising the rate at which the flow mode reorganises its damping behaviour.

For neutrals flowing in the backward direction (considering the particular value of $M_n=-0.5$), the overall behaviour remains qualitatively similar to the case of neutrals flowing in the direction of the magnetic field discussed above in the sense that the greatest changes in both phase speed and group speed still occur in the intermediate collisional regime, $X\sim 1$, where the ion–neutral coupling is most effective. The main difference is that the reversal of the neutral flow shifts the flow mode towards the negative phase (see the results of Paper~I) and group speeds, so that it now approaches and intersects the backward Alfv\'en wave rather than the forward one. In particular, the real part of the flow-mode group speed, $\mathrm{Re}(G)$, crosses the backward Alfv\'en $\mathrm{Re}(G)$ curve twice, indicating two distinct transport-level interactions between these modes. This is reflected in the imaginary part of the group speed, so that now the flow mode develops two positive maxima in $\mathrm{Im}(G)$, while the backward Alfv\'en branch shows a corresponding strong negative behaviour in the same collisional interval. By contrast, the forward Alfv\'en mode remains more clearly separated in $\mathrm{Re}(G)$, although it still exhibits substantial damping. Energetically, this behaviour suggests that the same collisional window redistributes the damping-to-energy ratio ${\tilde Q}_j/2{\tilde E}_j$ differently for the interacting modes. For the backward propagating Alfv\'en mode, collisions enhance the effective attenuation of neighbouring Fourier components, producing negative $\mathrm{Im}(G)$, whereas for the flow mode the rapid variation of ${\tilde Q}_j/2{\tilde E}_j$ with $X$ is strong enough to make $d\omega_i/dk$ positive, leading to $\mathrm{Im}(G)>0$. Thus, compared to the $M_n=0.5$ case, changing the sign of the neutral drift does not remove the peculiar behaviour of the flow mode, but it shifts the strongest transport-level interaction to the backward Alfv\'en mode and reverses the directional asymmetry of the system.


\subsection{Strongly ionised plasma (\texorpdfstring{$\chi=0.2$}{chi=0.2})}





We now consider the strongly ionised case, $\chi=0.2$, to determine how reducing the neutral inertia modifies the phase and group speed structure. The variation of the real (left panel) and imaginary (right panel) parts of the group speed as a function of the neutral Mach number ($M_n$) and collisional parameter ($X$) is shown in Figure 3. The results obtained for neutral Mach number $M_n=0.5$ are shown in Figure 4. For this case, the behaviour of both the phase speed and the group speed is simpler than in the weakly ionised regime; however, several similarities can be observed. The real part of the phase speed, $\mathrm{Re}(Y)$, shows that the forward and backward Alfv\'en waves remain largely separated and only weakly distorted by the neutral flow, while the flow mode stays centred near the neutral advection speed and undergoes only a modest variation with increasing collisional coupling. This already indicates that, in a strongly ionised plasma, the neutral flow affects the Alfv\'enic dynamics only indirectly through collisions, and that the magnetic character of the Alfv\'en modes remains dominant over the full range of $X$.

As explained in Paper~I, the imaginary part of the phase speed, $\mathrm{Im}(Y)$, confirms that all three modes are damped, with the strongest attenuation again occurring in the intermediate collisional regime. However, compared with the weakly ionised case, the damping profiles are shallower and much more regular, reflecting the reduced influence of neutrals on the overall dynamics. In particular, the flow mode remains the most heavily damped branch at low and intermediate $X$, but its interaction with the Alfv\'en modes is weaker than in the weakly ionised plasma.

The behaviour of the group speed follows the same general pattern as in the case of weak ionisation. The real part, $\mathrm{Re}(G)$, remains close to the corresponding values of $\mathrm{Re}(Y)$, and the deviations are relatively small. The forward and backward Alfv\'en modes preserve their positive and negative transport speeds, respectively, while the flow mode shows only a weak hump before relaxing towards its large-$X$ limit. Unlike in the weakly ionised case, there is no strong bending or repeated crossing of the flow mode group speed branch with the Alfv\'enic branches, indicating that transport-level interactions between the modes are much less pronounced. The fact that $\mathrm{Re}(G)$ remains close to $\mathrm{Re}(Y)$ indicates that the considered modes are only weakly dispersive in this parameter range. Energetically, this means that the speed of energy transport is approximately equal to the phase propagation speed, so that the modes retain a relatively coherent structure and undergo little internal spreading due to dispersion.

The same, much simpler structure is also reflected in the imaginary part of the group speed, $\mathrm{Im}(G)$. The two Alfv\'en modes retain negative values throughout, whereas the flow mode develops a single positive maximum in the intermediate collisional range. As before, the damping rate of the flow mode varies with wavenumber differently from the Alfv\'en modes. The fact that only one positive peak appears in $\mathrm{Im}(G)$, rather than the more complicated structure seen in the weakly ionised case, is consistent with the lack of strong branch interaction in $\mathrm{Re}(G)$. Energetically, this suggests that in the strong ionisation limit, the collisional redistribution of the damping-to-energy ratio ${\tilde Q}_j/2{\tilde E}_j$ is much smoother, so the Alfv\'en modes behave as ordinary damped wave packets, while the flow mode still responds most strongly to collisions, but without the more intricate restructuring found when neutrals dominate the inertia.

Although the flow mode lies closer to the forward Alfv\'en branch in both $\mathrm{Re}(Y)$ and $\mathrm{Re}(G)$, the positive maximum of its $\mathrm{Im}(G)$ occurs at approximately the same value of $X$ as the negative minimum of the backward Alfv\'en branch. This shows that the relevant coupling is not controlled only by proximity in the real part of the spectrum. Instead, the variation of $\mathrm{Im}(G)$ is governed by the changes in the damping rate, $\mathrm{Im}(G)$, and therefore reflects the branch that dominates the dissipative restructuring of the modes. In the present case, the backward Alfv\'en wave has the larger damping rate of the two Alfv\'en modes. The coincidence of the extrema therefore indicates that the same collisional range that produces the strongest dissipative response of the backward Alfv\'en mode also drives the most rapid variation of the damping properties of the flow mode. Thus, the interaction seen in $\mathrm{Im}(G)$ is primarily dissipative rather than kinematic, which explains why it is linked to the backward Alfv\'en branch even though the flow mode remains closer to the forward branch in $\mathrm{Re}(Y)$ and $\mathrm{Re}(G)$.

\begin{figure}
    \centering
       \begin{subfigure}[b]
       \centering
         \includegraphics[width=60mm]{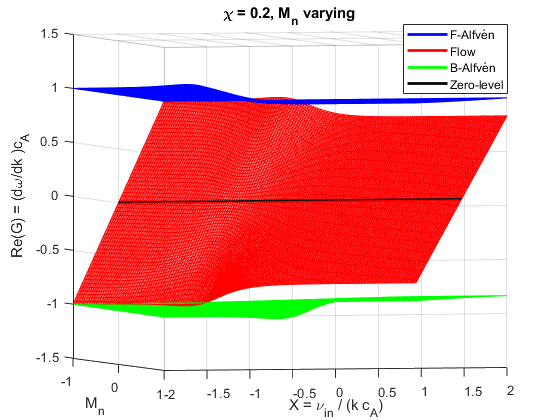}
         \centering
         \includegraphics[width=60mm]{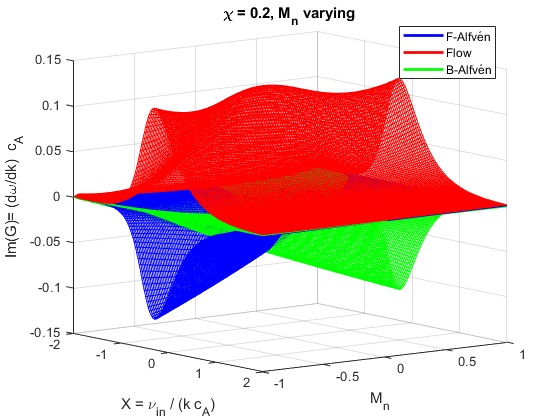}
              \caption{Similar to Figure 1, but here the curves are obtained for $\chi=0.2$ and for varying $M_n$.}
      \end{subfigure}
    \label{fig5}
\end{figure}
\begin{figure} [!ht]   
\centering
\includegraphics[width=120mm]{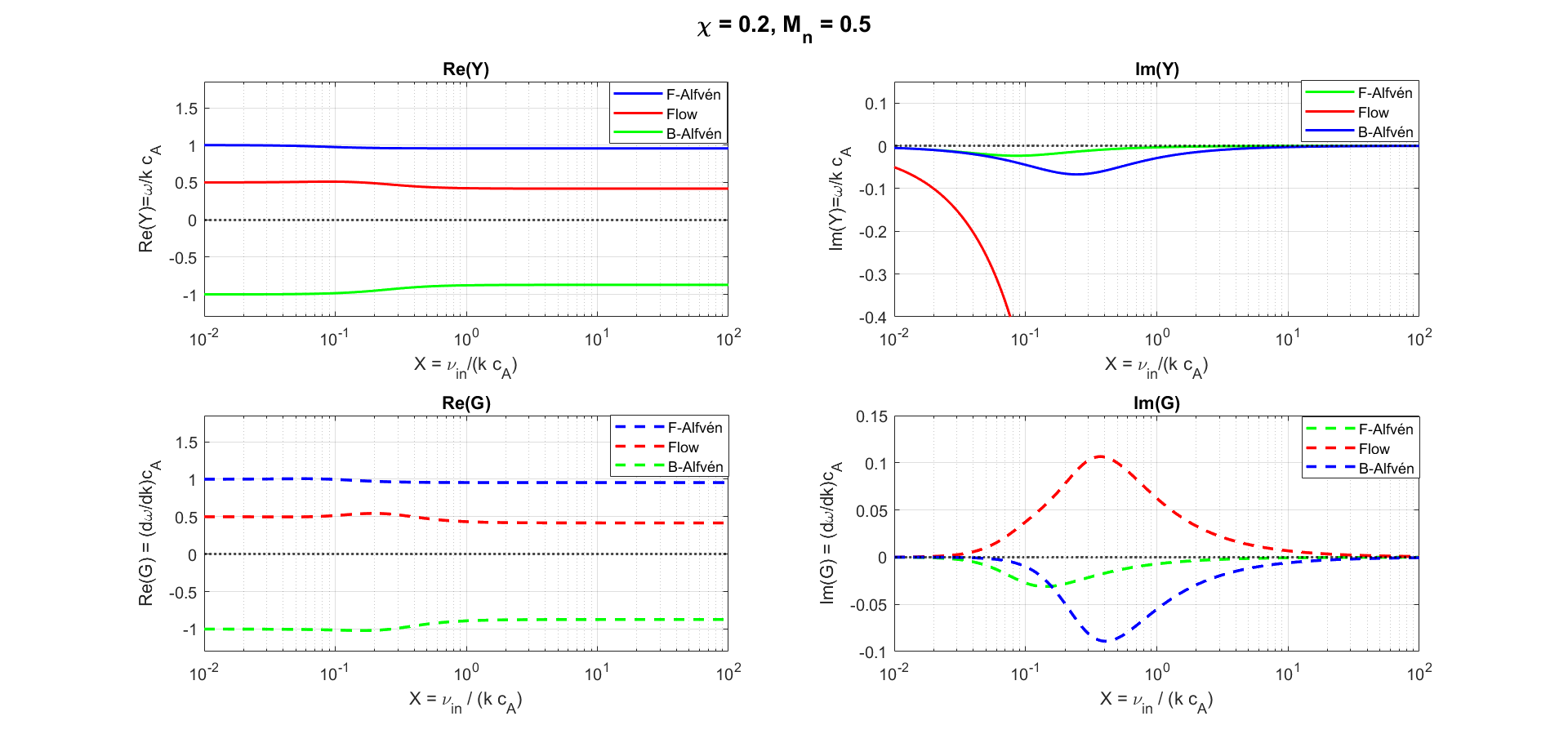}\small
 \caption{The variation of the real and imaginary parts of the dimensionless variables $Y$ and $G$ as functions of the collisional parameter $X$, with $\chi = 0.2$ for the particular value of $M_n = 0.5$.}
\label{fig6}
\end{figure}


A similar conclusion can be drawn in the case of $M_n<0$. Although now the flow mode is backward propagating, and therefore closer to the backward propagating Alfv\'en waves in both $\mathrm{Re}(Y)$ and $\mathrm{Re}(G)$, the forward propagating Alfv\'en wave is the one that dominates the dissipative restructuring in the collisional window where $\mathrm{Im}(G)$ develops its sharp extrema. As a result, the maximum in the imaginary part of the group speed corresponding to the flow mode coincides with the minimum in $\mathrm{Im}(G)$ corresponding to the forward Alfv\'en mode. 

\subsection{Special Case: Mode Conversion}

Paper~I identified a regime of mode conversion in a strongly ionised plasma for sufficiently large counterflow. Here, we examine how that same regime is reflected in the behaviour of the group speed. For the representative case $\chi=0.2$ and $M_n=-1.1$, Figure 5 shows the real and imaginary parts of the phase speed $Y$ (top row) and the corresponding group speed $G$ (bottom row) as functions of the collisional parameter $X$. Since the behaviour of the phase speed has already been discussed in Paper~I, the emphasis here is on the new transport and dissipative signatures revealed by the group speed.

First, the real parts of the phase and group speeds remain very close to one another, reflecting the weak dependence of $\mathrm{Re}(Y)$ on the collisional parameter $X$. This means that the energy speed is very close to the phase speed, so the waves are only weakly dispersive in the real part. 

For small values of $X$, the imaginary part of the group speed remains small for all three branches, although for different reasons. For the two Alfv\'en modes, both the damping rate $\mathrm{Im}(Y)$ and its variation with $X$ are weak in this regime, so $\mathrm{Im}(G)$ remains close to zero. The flow mode is still mainly a neutral-drift disturbance and may already display a relatively large damping rate, but this is largely balanced by the derivative term, so that the resulting $\mathrm{Im}(G)$ also remains small. In this regime, the collisional dissipation ${\tilde Q}_j$ is small, and even if the flow mode shows a noticeable change in ${\Gamma}_j$ with the change in the collisional coupling, the absolute level of dissipation is still low, and the stored energy is not yet reorganised strongly enough to produce a large imaginary part of the group speed.

As $X$ increases, some of the modes enter into a mode conversion regime, as discussed earlier in Paper~I. The forward Alfv\'en mode remains well separated from the other two modes. Its real part of the phase and group speed stays positive, and although it shows a modest hump before relaxing to its large values of $X$, it does not participate in the conversion. Its energy-transport speed becomes only weakly dependent on the strength of the collisional coupling. Energetically, this mode preserves its identity: it continues to transport energy forward in an essentially Alfv\'enic way. The imaginary part of the group speed preserves its properties, similar to the cases discussed earlier.

\begin{figure} [!ht]   
\centering
\includegraphics[width=125mm]{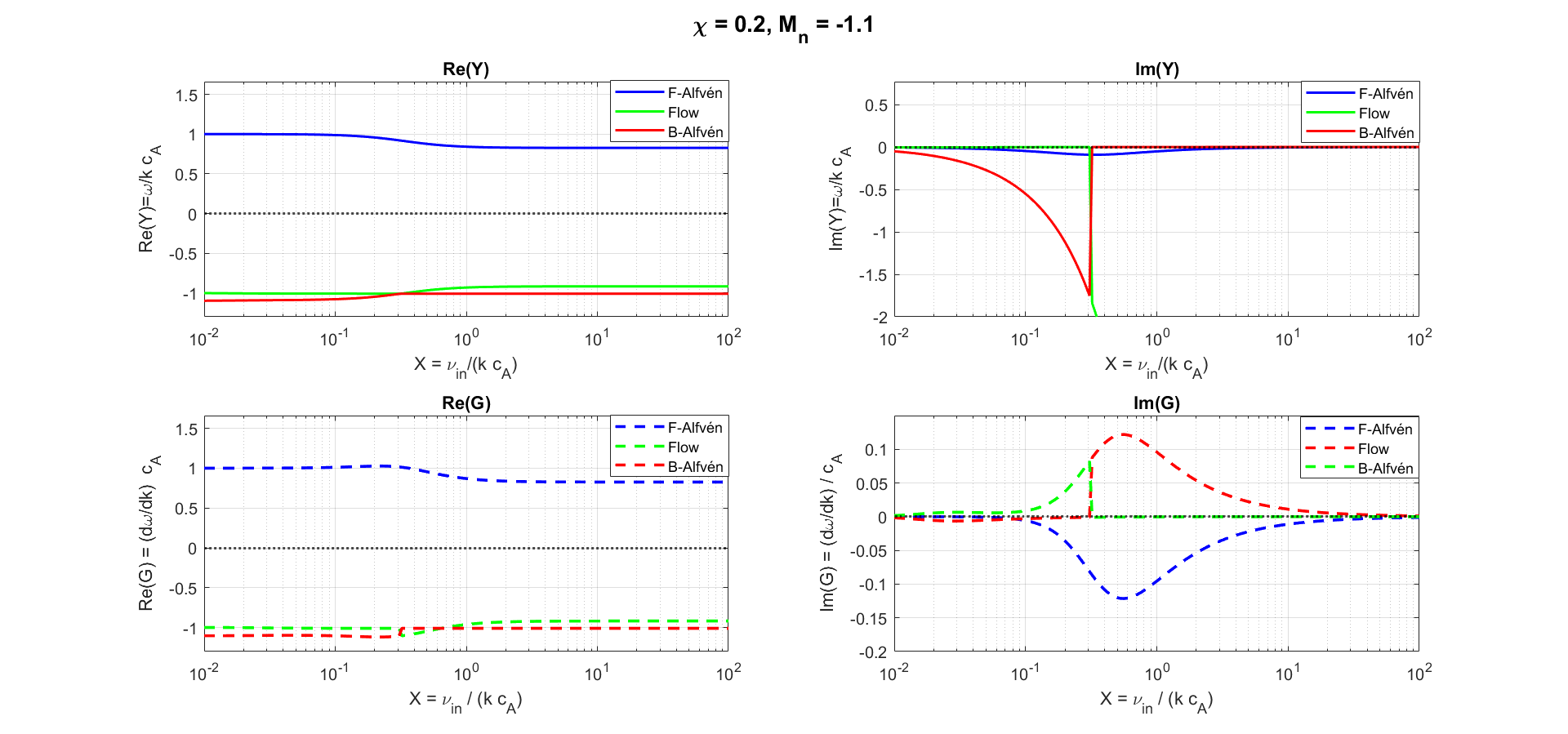}
\caption{The variation of the real and imaginary parts of the dimensionless variables $Y$ and $G$ as functions of the collisional parameter $X$, with $\chi=0.2$ for the particular value of $M_n=-1.1$.}
\label{fig8}
\end{figure}

The mode conversion occurs between the backward propagating Alfv\'en waves (whose transport is controlled mainly by the magnetic/ion component) and the flow mode (whose transport is tied more closely to the neutral drift). As the collisional coupling increases into the conversion region, ion–neutral coupling becomes strong enough that these two distinct transport channels are no longer independent. The packet transport speeds become nearly identical, which means that the system can no longer clearly distinguish between a “backward Alfv\'en” mode and a “flow” mode. The two left panels of Figure (\ref{fig8}) confirm that the mode conversion is not only about the interchange of the identity of participating modes, but also about the modes exchanging their energy-transport character.

From an energetic point of view, this behaviour means that the energy flux per unit stored wave energy becomes nearly the same for the two interacting branches. This is a natural consequence of hybridisation, i.e. the energy partition between magnetic and kinetic energy of the charged and neutral species is reorganised until the two modes temporarily support almost the same transport speed. Their subsequent separation then indicates that each branch leaves the interaction region carrying a new mixture of these energy components.

The imaginary part of the group speed (bottom right panel of Figure \ref{fig8}) provides the dissipative signature of the conversion. In contrast to the simpler parameter regimes, where the flow branch usually carries positive $\mathrm{Im}(G)$, here the backward Alfv\'en branch develops positive $\mathrm{Im}(G)$ in the conversion region, while the flow mode has only a weak imaginary group speed. This shows that the damping rate of this branch varies most strongly with wavelength near the conversion point. Energetically, this indicates that the strongest variation of the damping-to-energy ratio, ${\tilde Q}_j/(2{\tilde E}_j)$, is transferred from the flow mode to the backward Alfv\'en branch during hybridisation. At the same time, the small value of $\mathrm{Im}(G)$ for the flow mode implies that, although the mode may still be significantly damped, its damping becomes locally less sensitive to wavenumber. The conversion therefore redistributes not only the transport properties of the two interacting branches, but also the branch on which the strongest dissipative restructuring is concentrated.

In the limit $X\gg 1$, all three modes tend to asymptotic values of $\mathrm{Re}(G)$, while their imaginary parts approach zero. This behaviour reflects the onset of strong ion-neutral coupling. When the collisional time scale becomes much shorter than the wave period, ions and neutrals are forced to move almost together, so the system approaches an effective single-fluid regime. Kinematically, the phase speeds then become nearly independent of $X$, implying $d\mathrm{Re}(Y)/dX\to0$ and hence $\mathrm{Re}(G)\to \mathrm{Re}(Y)$, so that the energy transport speeds saturate. Energetically, the same limit corresponds to the suppression of the relative drift $v_i-v_n$, which reduces the collisional dissipation term $Q\propto \nu_{in}|v_i-v_n|^2$ despite the large collision frequency. Consequently, the damping rate tends to zero, $\mathrm{Im}(Y)\to 0$, and its $X$-dependence also weakens, leading to $\mathrm{Im}(G)\to 0$. Thus, the large-$X$ regime is characterised by propagation of the perturbations by a strongly coupled ion-neutral mixture with negligible differential damping.

From a solar physics perspective, these results suggest that the energy transport by Alfv\'en waves in the partially ionised lower solar atmosphere cannot be inferred solely from the phase speed. The real part of the group speed may differ substantially from the phase speed for flow-related modes, implying that the propagation of wave packet energy can deviate significantly from the apparent motion of phase fronts. In addition, the imaginary part of the group speed shows that ion-neutral collisions do not just damp the waves, but can also reshape the packet in a mode-dependent way through wavelength-dependent attenuation. This effect is strongest in the intermediate coupling regime, which is likely to be particularly relevant to the chromosphere, where partial ionisation, ion-neutral drift, and field-aligned flows are all expected to coexist. Our results suggest that chromospheric Alfv\'enic disturbances may undergo not only damping, but also substantial reorganisation of their transport properties, especially in structures with steady background flows such as spicules, fibrils, and prominences.
\section{Conclusion} 
\label{S-Conclusions} 

In this work, we have investigated the complex-valued group speed of Alfv\'en waves in a partially ionised plasma with steady, field-aligned ion and neutral flows, using a two-fluid description relevant to the lower solar atmosphere. Building on the phase speed analysis presented in Paper~I, we derived an explicit kinematic expression for the complex group speed from the dispersion relation and complemented it with an energetic interpretation based on the wave energy balance of the system.

Our analysis shows that the real and imaginary parts of the group speed carry distinct physical information. The real part describes the transport of the wave packet and, in the conservative limit, is directly related to the speed of energy transport. The imaginary part does not represent the damping rate itself, but rather the variation of that damping rate with wavenumber. In a dissipative two-fluid plasma,  ion-neutral collisions make the wave frequency complex and lead to wavelength-dependent attenuation.

For weakly ionised plasmas, we found that the flow mode is much more sensitive to neutral drift than the forward and backward Alfv\'en waves. In this regime, the imaginary part of the group speed is typically negative for the Alfv\'en modes but becomes positive for the flow mode, indicating a qualitatively different dependence of the damping rate on wavelength. The extrema of the real and imaginary parts of the group speed were shown to coincide with the inflexion points of the corresponding phase speed curves, identifying the collisionality range in which the propagation and damping properties of the modes are modified most rapidly.

In the strongly ionised regime, the overall structure of the solutions becomes smoother, reflecting the reduced dynamical role of neutrals. Nevertheless, the flow mode continues to exhibit a distinct group speed behaviour, and the imaginary part of the group speed remains a sensitive indicator of how collisional damping is redistributed among the modes. In particular, we found that proximity in the real part of the spectrum does not necessarily determine the branch that dominates the dissipative response.

A particularly interesting result arises in the mode conversion regime, where the flow and backward Alfv\'en branches exchange their character. In this case, the conversion takes place not only in the real part of the phase speed, as already shown in Paper~I, but also in the real part of the group speed, demonstrating that the conversion involves an exchange of transport properties as well as phase properties. At the same time, the imaginary part of the group speed suggests that the strongest dissipative restructuring is transferred between the interacting branches during the conversion. This shows that the complex group speed provides a more complete picture of mode interaction than the phase speed alone.

Our study demonstrates that the complex group speed is a powerful diagnostic of wave transport in partially ionised plasmas with flows. While the real part measures the propagation of wave packet energy, the imaginary part identifies where the damping properties of the modes are being reorganised most strongly. These results suggest that, in the partially ionised layers of the solar atmosphere, steady flows and ion-neutral coupling may substantially modify not only the damping of Alfv\'en waves, but also the way in which their energy is transported. 

 A final point concerns the stability of the flow mode. The presence of a relative ion-neutral flow represents, in principle, a reservoir of free energy, but this does not imply that the transverse disturbances considered here can extract that energy. In the present homogeneous configuration, the equilibrium flows are uniform and field-aligned, and their contribution appears in the perturbation energy flux rather than as a source term. The only non-conservative term in the energy balance is the ion-neutral frictional loss.  For the temporally damped modes considered here, with real \(k\), the imaginary part of the frequency is given by Eq. (\ref{eq:omegai_energy1}), where the right-hand side is negatively defined. Therefore, all three waves remain temporally stable. 

Flow-driven instabilities may arise in more general configurations, for example in the presence of velocity shear, interfaces (e.g. Kelvin-Helmholtz instability), or additional couplings that allow the equilibrium drift to perform work on the perturbations, but such mechanisms are absent from the present model.

\begin{acks}
 NFA acknowledges the King Khalid University and the Ministry of Education in the Kingdom of Saudi Arabia for their financial support. VF, SSAS, IB and GV are grateful to the STFC grants ST/V000977/1, ST/Y001532/1 and The Royal Society, International Exchanges Scheme 2023 Cost Share (NSTC), collaboration with Taiwan (IEC/R3/233017). VF is grateful to the STFC grant UKRI1165. SSAS and VF would like to thank the International Space Science Institute (ISSI Team 607).  
\end{acks}
 \begin{ethics}
\begin{conflict}
 The authors declare that they have no conflicts of interest.
\end{conflict}
 \end{ethics}

\bibliographystyle{spr-mp-sola}
\bibliography{sola_bibliography_example}  

\IfFileExists{\jobname.bbl}{} {\typeout{}
\typeout{****************************************************}
\typeout{****************************************************}
\typeout{** Please run "bibtex \jobname" to obtain} \typeout{**
the bibliography and then re-run LaTeX} \typeout{** twice to fix
the references !}
\typeout{****************************************************}
\typeout{****************************************************}
\typeout{}}
\end{document}